\documentclass[11pt,letterpaper]{article}
\usepackage[margin=1.12in,top=1in,bottom=1.06in,headheight=15pt]{geometry}
\usepackage[T1]{fontenc}
\usepackage{newtxtext}
\usepackage{amsmath,amsthm,newtxmath}
\usepackage{microtype,booktabs,xcolor,enumitem,fancyhdr}
\definecolor{link}{HTML}{005B68}
\usepackage[colorlinks=true,urlcolor=link,citecolor=link,linkcolor=link,
  pdftitle={Four ranks suffice for optimal additive distortion},
  pdfauthor={Joshua Nunley},pdfkeywords={social choice, additive distortion, minimax regret, top-k voting}]{hyperref}
\newcommand{\one}{\mathbf 1}
\newcommand{\adj}{\operatorname{adj}}
\newcommand{\val}{\operatorname{val}}
\newcommand{\loss}{\rho}
\newcommand{\lab}[1]{\par\smallskip\noindent\textbf{#1}}
\newcommand{\repo}{https://github.com/joshnunley/voting-optimality-theory}
\newcommand{\code}{\repo/blob/dc1bdd71e44e04676be4f9ba68a68dd8b738233c/checks/additive.py}
\newtheorem{theorem}{Theorem}
\newtheorem{proposition}[theorem]{Proposition}
\newtheorem{corollary}[theorem]{Corollary}
\newtheorem{lemma}[theorem]{Lemma}
\setlist{leftmargin=*,topsep=4pt,itemsep=2pt,parsep=0pt}
\allowdisplaybreaks[1]
\title{\vspace{-3em}\LARGE\bfseries Four ranks suffice for optimal additive distortion}
\author{Joshua Nunley}
\date{\small December 2026\vspace{-1em}}
\begin{document}
\maketitle
\begin{abstract}
The same ranking can reflect a slight preference or an overwhelming one. How much social welfare can be lost when voters report only rankings? Suppose each voter's nonnegative utilities sum to at most one. Kahng and Kehne bounded the optimal worst-case loss in mean utility between $5/18$ and $11/27$. We determine the sharp bound and give a polynomial-time voting rule that attains it using only each voter's first four ranks. Our rule extends their full-ranking algorithm, \textsc{AddOpt}. A single linear program computes a lottery with expected loss at most $0.2783015936\ldots$ for any number of voters and candidates. No randomized rule can guarantee a smaller uniform bound even with complete rankings. For ballots of length one, two and three the respective sharp losses are $1/2$, $1/3$ and $2/7$. The three-rank upper bound uses an integer certificate. Three-candidate elections approach the full-ranking bound arbitrarily closely. For three reported ranks, equality requires three equally popular favorites and a common second choice. We characterize the ballot frequencies near both extrema. For any fixed numbers of voters and candidates, four ranks preserve the exact worst-case loss over profiles whenever there are at least 35 voters.

\smallskip
\noindent OpenAI Codex developed the proofs and drafted the manuscript. Section~\ref{sec:tools} describes its role and the computational checks.
\end{abstract}

\section{Introduction}
Suppose a voter ranks $A$ above $B$ above $C$. The utilities $(.99,.01,0)$ and $(.51,.49,0)$ both explain that ballot. Choosing $B$ over $A$ costs the voter $.98$ in the first case and $.02$ in the second. In a close election, differences in how strongly voters feel can determine which candidate would give the electorate the highest mean utility.

How well can a voting rule do without that information? One way to answer is to compare the best candidate's mean utility with the expected mean utility of the winner. The largest such difference over compatible utilities is the rule's \emph{additive distortion} on that election. Allowing a lottery over winners lets the rule hedge against several ways of assigning intensities to the same rankings.

Kahng and Kehne~\cite{kk} ask this question when each voter has at most one unit of nonnegative utility to distribute across candidates. Their algorithm, \textsc{AddOpt}, finds the lottery of smallest additive distortion for any given profile. Their open question asks how large this minimum can be over \emph{all} profiles. A three-candidate cycle with equally sized blocs forces a loss of $5/18$ per voter. Their Best-or-Bust rule guarantees at most $11/27$.

\subsection{A ten-voter example}
The symmetric cycle comes close to the answer. Consider these rankings, written from best to worst, and their regret matrix $M$.
\[
\begin{array}{c|rrrr}
 \text{Order}&ACB&BCA&CAB&CBA\\ \hline
 \text{Voters}&4&4&1&1
\end{array}
\qquad
 M=\frac1{20}\begin{pmatrix}0&9&8\\9&0&8\\8&8&0\end{pmatrix}.
\]
Entry $M_{ab}$ is the largest mean advantage of rival $a$ over winner $b$. For example, $A$ can gain one unit over $B$ from each of the four $ACB$ ballots and half a unit from the $CAB$ ballot. This gives $M_{AB}=.45$. For a fixed rival, the same utilities attain all entries of its row simultaneously, as shown in Proposition~\ref{prop:game}.

Let $z=(8,8,7)^\top/23$. Direct multiplication gives
\[
                     Mz=\tfrac{32}{115}\one,\qquad
                     z^\top M=\tfrac{32}{115}\one^\top.
\]
The first equality shows that electing according to $z$ limits the loss to $32/115$ against every rival. The second shows that any lottery loses at least that much against some rival, since the weighted average of its row payoffs is $32/115$. Hence the optimal loss here is
\[
                     \frac{32}{115}=\frac5{18}+\frac1{2070}.
\]
Can further changes to the proportions, or a larger set of candidates, force substantially more loss?

\subsection{Results and approach}
The ten-voter example is within $.000041$ of the sharp bound $\gamma=0.2783015936\ldots$. The rule attaining this bound asks for just the first four ranks, however large the field. It extends Kahng and Kehne's \textsc{AddOpt} to partial rankings. For each possible rival it computes the largest advantage that rival could have over the lottery, allowing every completion of the ballots. It then chooses winning probabilities that minimize the largest of these advantages.

There are two levels of optimality. On each observed profile, the rule minimizes worst-case loss given those four ranks. Across all elections, its worst-case guarantee matches the best possible with complete rankings. Theorem~\ref{thm:sharp} establishes the second claim. The table shows how the guarantee changes with ballot length, taking the supremum over both voter and candidate counts.

\begin{center}
\begin{tabular}{@{}lll@{}}
\toprule
Information on each ballot & Optimal worst-case loss & Approximation \\
\midrule
First choice & $1/2$ & $0.50000$ \\
First two & $1/3$ & $0.33333$ \\
First three & $2/7$ & $0.28571$ \\
First four or more & $\gamma$ & $0.27830$ \\
Full ranking & $\gamma$ & $0.27830$ \\
\bottomrule
\end{tabular}
\end{center}
The distinction between three candidates and four positions is essential. If every ranking is known, we can prove that the hardest elections concentrate on three names. When only three positions are known, the identities of the next candidates can themselves be a source of regret. Section~\ref{sec:model} gives a five-candidate example. It is the only way to attain the three-place bound, up to relabeling, replication and the identities of the third choices (Theorem~\ref{thm:three}).

The upper bound starts from the dual of \textsc{AddOpt}. Fix the weights on the rival candidates. Finite minimax then allows us to exchange the choice of a profile with the choice of a winner lottery. This leaves a single task. For each vector of rival weights, find one lottery that bounds the weighted loss on \emph{every individual ballot}. A candidate ranked $j$th can receive at most $1/j$ of the voter's utility budget. We exploit this decay to handle all but one case with a simple threshold on the weights. In the remaining case, three rivals have comparable weights. We solve their game exactly and show that its solution withstands the insertion of other candidates, even with four-place ballots.

The proof also describes all near-worst elections. Within $\varepsilon$ of the sharp loss, all but $O(\varepsilon)$ of the ballots start with one of three ordered pairs, up to relabeling. Their frequencies are within $O(\sqrt{\varepsilon})$ of fixed proportions whose rounded values are $43.26\%$, $37.26\%$ and $19.48\%$. The constants are independent of the number of candidates.

\subsection{Related work}
Caragiannis, Nath, Procaccia and Shah~\cite{cnps} study regret in implicit utilitarian voting, including the choice of subsets. They give bounds for randomized rules as well as the sharp single-winner deterministic loss of $1/2$. Kahng and Kehne~\cite{kk} study the unit-capped model used here. In their full version, Claim 3.2, Theorem 3.9 and Theorem 3.12 give the lower bound, the upper bound and the profile program, respectively. Their randomized scoring rule is asymptotically optimal within their scoring class. We use their program and determine its supremum over profiles, the question raised in their conclusion and in Chapter~3 of Kehne~\cite{kehne}. We divide total regret by the number of voters throughout.

How many ranks suffice depends on the objective. With unit-sum utilities and a welfare \emph{ratio}, optimal randomized distortion has order $\sqrt m$ for $m$ candidates with full rankings~\cite{ekps} and order $\max\{\sqrt m,m/s\}$ with the first $s$ ranks~\cite{bhls}. Thus preserving the full-ranking order of growth requires at least order $\sqrt m$ ranks. For additive loss four ranks preserve the exact universal bound. A different question about truncation asks how well short ballots approximate the outcome of a specified rule~\cite{abl}.

\section{The model and the main results}\label{sec:model}
There are $n\ge1$ voters and $m\ge2$ candidates. Let $\Delta_m$ be the probability simplex on the candidates. Each voter $i$ has utilities $u_i(a)\ge0$ satisfying $\sum_a u_i(a)\le1$. A strict ranking lists candidates in weakly decreasing order of utility. A prefix reports its first $s$ places, or all $m$ if $s\ge m$. A utility profile is compatible with the reports $\sigma$ if each ballot has a completion in that order. No distributional assumption is made on the utilities or the rankings.

Write $W(a)=n^{-1}\sum_i u_i(a)$. For a randomized rule choosing the lottery $p\in\Delta_m$, the loss is $\max_a W(a)-\sum_b p_b W(b)$. Only the choice of winner is randomized. The adversary chooses utilities knowing the lottery, before its draw. Define
\[
 \loss(\sigma)=\min_{p\in\Delta_m}\max_{u\ \mathrm{compatible\ with}\ \sigma}
      \max_a\bigg(W(a)-\sum_b p_bW(b)\bigg).
\]
A rule can choose a lottery separately for every profile, so the largest $\loss(\sigma)$ is exactly the minimax loss over all randomized rules. Denote this maximum by $R_{n,m}$ for full rankings and $R^{(s)}_{n,m}$ for prefixes. Put $C_s=\sup_{n,m} R^{(s)}_{n,m}$. A rule can discard information, so $R^{(s)}_{n,m}$ is nonincreasing in $s$.

\begin{theorem}[Sharp additive distortion]\label{thm:sharp}
Let $\gamma=0.27830159364469009\ldots$ be the unique positive root of
\begin{equation}\label{eq:root}
 5\gamma^5+42\gamma^4+5348\gamma^3+93960\gamma^2-1728\gamma-6912=0.
\end{equation}
Then
\[
 \sup_{n,m}R_{n,m}=C_4=\gamma, \qquad C_3=2/7>\gamma.
\]
For every $n$ and $m\ge3$, $R_{n,m}=R_{n,3}$ and $0\le \gamma-R_{n,3}=O(n^{-2})$. For $n\ge35$ and $m\ge3$,
\[
                   R^{(4)}_{n,m}=R_{n,m}=R_{n,3}.
\]
The four-rank rule in Section~\ref{sec:rule} guarantees loss at most $\gamma$ on every profile. The same statements hold if every voter's utilities must sum to exactly one.
\end{theorem}
The fixed-size qualification matters. With four voters and six candidates, four ranks can cost at least $11/40$, whereas full rankings cost at most $3/11$. Section~\ref{sec:finite} proves both statements. We give 35 as a sufficient threshold. Even above it, equality of the maxima allows truncation to increase the loss on particular profiles.

\subsection{Computing the optimal lottery}\label{sec:game}
Write $r_i(a)$ for the rank of $a$ on ballot $i$, starting at one. For a full profile define the regret matrix
\begin{equation}\label{eq:regret}
 A_{ab}=\frac1n\sum_i\frac{\one_{\{r_i(a)<r_i(b)\}}}{r_i(a)}.
\end{equation}
Row $a$ is a rival against which the winner is evaluated, and column $b$ is a possible winner. For prefixes retain the same contribution when the row name is reported, counting every unreported name as lower. An unreported row contributes zero against reported names and $1/(s+1)$ against each \emph{other} unreported name. The diagonal is always zero.

\begin{proposition}[Profile program, extending Kahng and Kehne {\cite{kk}}]\label{prop:game}
For either information format the optimal loss is the value of the matrix game
\begin{equation}\label{eq:game}
 \loss(\sigma)=\val(A)=\min_{p\in\Delta_m}\max_{q\in\Delta_m}q^\top A p
              =\max_{q\in\Delta_m}\min_{p\in\Delta_m}q^\top A p .
\end{equation}
In particular, the voting rule minimizes $t$ subject to $Ap\le t\one$ and $p\in\Delta_m$.
\end{proposition}
\begin{proof}
Fix a rival $a$ and a completed ranking. All candidates ranked above $a$ are worth at least $u_i(a)$ to voter $i$, and $u_i(a)\le 1/r_i(a)$. Hence
\[
 u_i(a)-\sum_b p_b u_i(b)\le
                  \frac{\sum_{r_i(b)>r_i(a)}p_b}{r_i(a)}.
\]
Dividing one unit equally among the candidates through $a$ attains equality. If $a$ is unreported, placing it first among the omitted names maximizes this expression. That single completion works simultaneously for all columns in the row. Different rivals can require different completions, which is allowed since the two maxima over rivals and utilities commute. Now average over voters and use finite minimax. This extends the unit-sum reduction of Kahng and Kehne~\cite[Lemma~3.1]{kk} to prefixes. Strict utility gaps give the same supremum by mixing in arbitrarily small strictly decreasing allocations.
\end{proof}

\subsection{A voting rule using four ranks}\label{sec:rule}
Each voter lists the first four names in order, or all names if fewer. For a rival in position $j$, take the probability that $p$ elects someone ranked lower and divide it by $j$. This gives the rival's largest possible advantage on that ballot. An unlisted rival could be fifth, so its largest advantage is one fifth of the probability on the \emph{other} unlisted names. These observations give the following implementation of Proposition~\ref{prop:game}.

\begin{center}
\begin{minipage}{.96\linewidth}
\hrule\medskip
\textbf{Algorithm 1. Four-rank extension of \textsc{AddOpt}}
\begin{enumerate}
\item For ballot $i$ with listed set $T_i$, write $P_i(p)=1-\sum_{b\in T_i}p_b$ for the unlisted probability mass. For each rival $a$, form
\[
  L_{ia}(p)=
   \begin{cases}
    \displaystyle\frac{1-\sum_{b\in T_i:\,r_i(b)\le r_i(a)}p_b}{r_i(a)}
          & a\in T_i,\\[6pt]
    \displaystyle\frac{P_i(p)-p_a}{5} & a\notin T_i.
   \end{cases}
\]
\item Minimize $t$ over $p\in\Delta_m$ and $t\in\mathbb R$ subject to
$\frac1n\sum_i L_{ia}(p)\le t$ for each candidate $a$.
\item Draw the winner from any minimizing lottery $p$. The optimal $t$ is its exact worst-case loss on the reported profile.
\end{enumerate}
\medskip\hrule
\end{minipage}
\end{center}

\lab{Size of the program.} The program has $m$ winning probabilities and one extra variable. It admits a representation with $O(n+m)$ nonzero coefficients, even if many candidates never appear together. To see this, put $\beta_i=P_i(p)/5$ and $\bar\beta=n^{-1}\sum_i\beta_i$. Each constraint becomes
\[
 -\frac{p_a}{5}+\frac1n\sum_{i:\,a\in T_i}
       \left(L_{ia}(p)-\beta_i+\frac{p_a}{5}\right)\le t-\bar\beta .
\]
Use $z=t-\bar\beta$ as the free variable and minimize $z+\bar\beta$. Each ballot adds terms to at most four rows. Each added term involves at most four listed names. The objective and the simplex constraint use at most $m$ probabilities. The coefficients are rational with polynomial encoding length, so a linear programming algorithm computes an optimal lottery in polynomial time. The \href{\repo/blob/dc1bdd71e44e04676be4f9ba68a68dd8b738233c/examples/four_ranks.py}{reference implementation} uses this sparse form.

\subsection{Two examples}
\lab{A full profile close to the bound.} Consider 100 voters. Of these, 43 report $ACB$, 37 report $BCA$ and 20 report $CBA$, writing the favorite first. The regret matrix and optimal lotteries are
\[
 A=\frac1{200}\begin{pmatrix}0&86&86\\94&0&74\\77&83&0\end{pmatrix},\qquad
 p=\frac1{1043}\begin{pmatrix}368\\358\\317\end{pmatrix},\qquad
 q=\frac1{10430}\begin{pmatrix}3679\\3569\\3182\end{pmatrix}.
\]
For instance, electing $A$ can lose $.47$ to $B$. The 37 voters ranking $B$ first can each put their unit on $B$, the 20 ranking $B$ second can split theirs between $C$ and $B$, and the other 43 can value all three equally. The worst losses from electing $B$ and $C$ are both $.43$. The displayed $p$ equalizes the three rows and $q$ equalizes the columns, giving the common value $1161/4172\simeq .278284$. Section~\ref{sec:finite} explains how to check that this is the worst possible value for 100 voters.

\lab{Three places can cost more.} Take five names $A,B,C,D,E$. The three equally frequent prefixes are
\[
                   ADE,\qquad BDE,\qquad CDE .
\]
Use the rival lottery $(2,2,2,1,0)/7$ on these five names. Each of the first three names heads one ballot and is omitted on two. Fix one of them as winner. Each of the latter ballots contributes
\[
                       2/7+1/14+1/14=3/7
\]
against that winner, including the possibility of placing the other omitted name fourth. The average is $2/7$. Against $D$ the average is also $2/7$, and against $E$ it is $5/14$. Thus the loss is at least $2/7>\gamma$. The lottery $(2,2,2,1,0)/7$ itself attains this lower bound. Each of the first four rows pays $2/7$ against it and the last row pays $4/21$.

\subsection{From all profiles to one ballot}\label{sec:one}
Fix the candidate set and let $M(\pi)$ denote the matrix for one ballot $\pi$, full or truncated. Put $L_\pi(q,p)=q^\top M(\pi)p$. On a full ranking, index both vectors in the order of the ballot. Then
\[
                     L_\pi(q,p)=\sum_{i=1}^m \frac{q_i}{i}\sum_{j>i}p_j .
\]
For a prefix, use these terms through position $s$ and add
\begin{equation}\label{eq:omitted}
       \frac1{s+1}\sum_{i\in U} q_i\sum_{j\in U\setminus\{i\}}p_j ,
\end{equation}
where $U$ is the unreported set.

\begin{lemma}[One-ballot reduction]\label{lem:single}
For either format, the supremum of $\loss$ over finite electorates on a fixed candidate set is
\[
                    \max_q\min_p\max_\pi L_\pi(q,p).
\]
\end{lemma}
\begin{proof}
Allow arbitrary distributions $\mu$ on ballots. Rational frequencies are dense, and the game value is continuous in the matrix entries, so the supremum is unchanged. By~\eqref{eq:game} maximize jointly over $\mu$ and $q$. For fixed $q$ the payoff $\sum_\pi\mu_\pi L_\pi(q,p)$ is bilinear in $\mu,p$. Interchanging their maximum and minimum by finite minimax gives the result.
\end{proof}
The lemma separates two different uses of a lottery. A response $p(q)$ that bounds every ballot is a tool for proving a universal guarantee. The election rule itself takes the observed matrix as input and solves Proposition~\ref{prop:game}. It never has to guess $q$.

\lab{Organization of the proof.}
Section~\ref{sec:core} solves the game when three rivals carry comparable weights and constructs a matching lower bound. Section~\ref{sec:reduce} gives two estimates that extend the solution to any number of candidates. We isolate their finite arithmetic in Appendices~\ref{sec:aff} and~\ref{sec:extra}. Section~\ref{sec:structure} then derives the structure of near-worst profiles. The fixed-electorate and short-ballot results follow in Sections~\ref{sec:finite} and~\ref{sec:short}.

\section{The three-rival game}\label{sec:core}
Suppose $q=(a,b,c)$ with $a\ge b\ge c\ge .22$. Use $A,B,C$ as the corresponding candidate names. Consider just the orders $ACB,BCA,CBA$. With the lottery coordinates in name order, the three payoffs are the entries of $Xp$ where
\[
 X=\begin{pmatrix}
   0&a+c/2&a\\
   b+c/2&0&b\\
   c+b/2&c&0
 \end{pmatrix}.
\]
Here the rows are \emph{ballots}, while the rows of $A$ in~\eqref{eq:regret} are rivals. For example, on $ACB$ electing $B$ incurs one unit against $A$ and half a unit against $C$, giving the entry $a+c/2$. The three chosen rows will suffice because once a first choice is fixed, the two possible orders of the remaining names can be compared explicitly.

Put $x=\adj(X)\one$, $y=\adj(X)^\top\one$, $Z=\sum_i x_i=\sum_i y_i$ and $D=\det X$.

\begin{lemma}\label{lem:core}
The value against all six rankings for this $q$ is $D/Z$. A response is $p=x/Z$ and a worst distribution of rankings uses the three rows of $X$ with probabilities $y/Z$.
\end{lemma}
\begin{proof}
Direct multiplication gives
\begin{align*}
 x_1 &=a(1-a)-bc/2,& x_2&=(a^2-a-b^2+2b)/2,\\
 x_3 &=(2a^2+ac-2a+3c)/4,& Z&=(1-a)(3+a-b)/4,\\
 y_1 &=(1-a)^2/2,& y_2&=c(3a+c+1)/4,\qquad y_3=ab-c^2/4 .
\end{align*}
All entries of $y$ are positive. So are $x_1$ and $x_3$, using $2a(1-a)\le1/2<3c$ for the latter. Furthermore
\[
     x_1 b-x_2 a=(a-b)((a+b)c-ab)/2,\qquad
     x_2 c-x_3 b=(b-c)x_1/2 .
\]
The right sides are nonnegative since $ab/(a+b)\le(1-c)/4<c$. Thus $x_1/a\ge x_2/b\ge x_3/c>0$. With the first name fixed, the only varying term is $q_jp_k/2$ for second name $j$ and last name $k$. It is larger when the larger remaining ratio is last. These are exactly the choices in $X$, allowing ties. Now $Xx=D\one$ and $y^\top X=D\one^\top$ give both bounds.
\end{proof}

\subsection{Why the constant is algebraic}
The symmetric case $a=b=c$ gives $5/18$. Allowing unequal weights introduces two parameters. At the optimum, a quadratic in one of them and then a quartic in the other must each have a double root. These two tangencies determine the constant.
\begin{lemma}\label{lem:root}
The maximum of $D/Z$ on the preceding triangle is the number $\gamma$ in~\eqref{eq:root}. It has a unique maximizing triple.
\end{lemma}
\begin{proof}
Use $u=a-b$, $v=b-c$. The triangle is $u,v\ge0$, $u+2v\le .34$. Expand
\begin{align*}
 36(D-wZ)={}&7u^3+(6w-9)u^2+(12w-3)u+5-18w\\
 &+(10u^2+3uw-8u+9w-2)v-(7-u)v^2 .
\end{align*}
As a quadratic in $v$ its discriminant is $9H_w(u)$ where
\begin{align*}
 H_w(u)={}&8u^4+4(w+2)u^3+(w^2+28w-24)u^2\\
           &+(6w^2+28w-8)u+9w^2-60w+16 .
\end{align*}
For $5/18\le w\le .28$ this quartic is strictly concave on $[0,.34]$. Its second derivative is increasing there and negative even at $.34$ and $w=.28$. Its first derivative is positive at zero and negative at $.02$ throughout the stated range of $w$. At its unique maximizer the vertex of the quadratic in $v$ lies in $(0,.05)$ and is feasible. Thus the sign of the maximum of $D-wZ$ is the sign of $\max H_w$. The value $5/18$ is obtained at $a=b=c$. At $w=.28$ even the tangent to $H_w$ at zero is negative on $[0,.02]$.

At the required maximum $w$, the quartic therefore has a double root. Its discriminant is
\[
     -131072\,w^2(5w^5+42w^4+5348w^3+93960w^2-1728w-6912).
\]
The polynomial in parentheses has just one positive root by Descartes' rule of signs. This proves the value and uniqueness. The \href{\code}{exact checks} verify the discriminant and bracket this root in an interval of length $10^{-17}$.
\end{proof}

Write $q_*$ for the maximizing triple, $p_*=x/Z$ and $\mu_*=y/Z$ evaluated there. For explicit bounds, the polynomial in~\eqref{eq:root} changes sign between $.27830159364469009$ and $.27830159364469010$. Substitution in $H_\gamma'$ brackets the maximizing $u$ between $.008$ and $.0081$. The vertex
\[
             v_\gamma(u)=\frac{10u^2+3u\gamma-8u+9\gamma-2}{2(7-u)}
\]
then lies between $.0319$ and $.0321$. In particular the first two coordinates of $\mu_*$ lie in $(.43,.44)$ and $(.37,.38)$, respectively.

To five decimal places the three distributions are
\[
\begin{array}{ll}
 q_*   & (.34936,.34133,.30931) \quad\text{rival weights on } A,B,C,\\
 \mu_* & (.43260,.37256,.19484) \quad\text{frequencies of } ACB,BCA,CBA,\\
 p_*   & (.35668,.34627,.29705) \quad\text{winning probabilities of } A,B,C.
\end{array}
\]
The difference between $\gamma$ and $5/18$ is about $.000524$ per voter. No finite, equally weighted profile has optimal loss exactly $\gamma$. Its linear program has rational data and hence a rational value. By the rational root theorem, a rational root of~\eqref{eq:root} would have denominator dividing five, impossible in the displayed interval.

\subsection{Approaching the maximum with whole voters}
The preceding construction gives the lower bound even when more candidates run. Append every extra name below the three. Against the displayed rival lottery, an extra name as winner costs at least $1/3$ on every ballot. This extends the lower bound to every $m\ge3$. The following rate of approximation will be useful for equal-weight electorates.

\begin{proposition}\label{prop:round}
For each $n$ there is a profile on three names whose value is at least $\gamma-O(n^{-2})$.
\end{proposition}
\begin{proof}
Let $A(\mu)$ be the ordinary regret matrix of a distribution $\mu$ on these orders. Then
\[
            q_*^\top A(\mu_*)=\gamma\one^\top,\qquad
            A(\mu_*)p_*=\gamma\one .
\]
The first equality follows from $y^\top X=D\one^\top$. For the second, differentiate $\mu(q)^\top X(q)p(q)=D/Z$ at the interior maximum. The terms differentiating the lotteries vanish by the equalities for $X$ and the constant sums of probabilities. The remaining derivative in any direction $d$ of sum zero is $d^\top A(\mu_*)p_*$. Hence all entries are equal.

All off-diagonal entries of $A(\mu_*)$ are positive, so its determinant is positive. In a neighborhood, solving the two equalizing systems and normalizing gives positive probabilities, smooth in $\mu$, and the value $V(\mu)$ is smooth. Its derivative along a change of frequencies of sum zero vanishes, since all three orders have payoff $\gamma$ against $q_*,p_*$. Rounding the three frequencies to multiples of $1/n$ with sum one changes each by at most $1/n$. Taylor's theorem gives the claim.
\end{proof}

The concentration on three orders is also forced at equality in the three-name game. At $q_*$ both ratio comparisons in Lemma~\ref{lem:core} are strict. All omitted orders give strictly smaller payoffs against $p_*$. To reach the value, the mixture over the other three must equalize the columns since $p_*$ is positive. The invertibility of $X$ then gives precisely $\mu_*$.

\section{Why three rivals suffice}\label{sec:reduce}
For a full ranking set $h=18/65$. For a ballot reporting four places set $h_4=.27821$. In both cases the threshold is strictly below $\gamma$. All finite decimals in inequalities denote exact rationals.

\subsection{The first response}
A useful way to suppress small rival weights is to subtract a common amount after rescaling. Take $\lambda=3/25$, and choose $\tau>0$ so that
\begin{equation}\label{eq:first}
             p_i=(\tau q_i-\lambda)_+,\qquad \sum_i p_i=1.
\end{equation}
Such a $\tau$ exists and is unique since the sum is continuous and strictly increasing once positive. Call the candidates with $p_i>0$ active and denote their set by $S$. With $t_i=\tau q_i-p_i$ we have
\[
 q_i=\frac{p_i+t_i}{1+\sum_jt_j},\qquad
 t_i=\lambda\quad(i\in S),\qquad 0\le t_i\le\lambda\quad(i\notin S).
\]
If many rivals survive the threshold, their weights have to be spread thinly. If only one or two survive, the response concentrates on them. To quantify both effects, fix the $t_i$. Each ballot now gives a quadratic in the probabilities $p_i$, and each survivor adds $\lambda$ to the denominator. The choice $\lambda=3/25$ keeps the quadratic bounds for both formats below $\gamma$ except in the same three-name case.

\begin{lemma}[Localization]\label{lem:loc}
If the first response has payoff at least $h$ on some full ranking or at least $h_4$ on some four-place ballot, then $|S|=3$. Dividing all rival weights by $\sum_{i\in S}q_i$, each active weight is in $(.22,.44)$ and each other weight is at most $T=3/34$.
\end{lemma}
The calculation in Appendix~\ref{sec:aff} uses the negative squares obtained by expressing the quadratic in successive tail sums. The only case that can reach the threshold has three positive coordinates. For four-place ballots the closest competing case has two reported and two omitted positive coordinates. Its bound is $34741/124875< h_4$.

\subsection{The second response}
In the exceptional case of Lemma~\ref{lem:loc}, order the active names by decreasing rival weights and normalize those weights to $(a,b,c)$. Use the three-name lottery $x/Z$ of Lemma~\ref{lem:core} on $S$, with zero elsewhere. The original rival distribution $q$ remains in the payoff. Call a candidate outside $S$ an outsider.

\begin{lemma}[Insertion of other candidates]\label{lem:outside}
The second response bounds $L_\pi(q,p)$ by $\gamma$ on every full ranking and every four-place ballot. With full rankings the bound improves to $.244$ if the first candidate is an outsider and $.267$ if the first outsider is second. With four places the bound is at most $.274$ whenever an outsider occurs in the first two places.
\end{lemma}
\begin{proof}
Suppose the first two names are active. Their contributions, in units where the active rival weights sum to one, give exactly the three-name payoff, since the last active name has no response mass below it. Every outsider has coefficient at most $\max_i p_i/3$ in those units. By Lemma~\ref{lem:core}, $p_1$ is largest, $x_1\le 1/4$ and $Z\ge .56\cdot3/4$. Thus this coefficient is below $\gamma$. Restoring the denominator gives a weighted average of quantities at most $\gamma$.

For the other ballots, inserting an outsider early reduces the contributions of the active names below it. Appendix~\ref{sec:extra} checks the resulting inequalities by expanding cubics in three nonnegative variables. Only the first four positions require separate consideration, as every later coefficient is at most $1/5$.
\end{proof}

\lab{Universal bound.} For every $q$, the first response either bounds all ballots by the applicable threshold or allows the second response. Lemma~\ref{lem:single} gives the upper bound $\gamma$ in both formats. Proposition~\ref{prop:round} supplies the matching supremum, and the five-candidate example in Section~\ref{sec:model} proves that three positions cannot attain it.

\section{Elections close to the worst case}\label{sec:structure}
The preceding argument locates three candidates using an optimal rival distribution. The next result identifies them directly from the ballots. All results in this section allow arbitrary nonnegative voter weights summing to one, with ballot frequencies and averages taken with those weights.

\begin{theorem}[Identifying the optimal lottery]\label{thm:structure}
Suppose $\loss(\sigma)\ge h$ with full rankings or $\loss(\sigma)\ge h_4$ with four reported ranks. Exactly three names occur in the first two places on strictly more than $1/8$ of the ballots each. Let $S$ be these names and $B=A_{SS}$, using the original matrix entries. The unique optimal lottery is positive on $S$, zero elsewhere, and satisfies
\[
        p_S=\frac{\adj(B)\one}{\one^\top\adj(B)\one},\qquad
        \loss(\sigma)=\frac{\det B}{\one^\top\adj(B)\one}.
\]
\end{theorem}
The threshold is important. With all permutations equally frequent, every off-diagonal entry of $A$ has the same positive value. The unique optimum then gives every candidate equal probability.

\subsection{The frequency of early outsiders}
Take an optimal rival distribution $q$ in~\eqref{eq:game}. The first response has average payoff at least $\loss(\sigma)$, so Lemma~\ref{lem:loc} identifies three active names. Let $f_1$ be the fraction of ballots starting with an outsider and $f_2$ the fraction starting with an active name followed by an outsider. Write $f=f_1+f_2$ and $\varepsilon=\gamma-\loss(\sigma)$. Applying Lemma~\ref{lem:outside} to the second response gives
\begin{align}
 (\gamma-.244)f_1+(\gamma-.267)f_2&\le\varepsilon &&\text{(full rankings)},\label{eq:freq}\\
 (\gamma-.274)f&\le\varepsilon &&\text{(four ranks)}.\label{eq:freq4}
\end{align}
Thus $f<1/8$ for full rankings, and $f<.022$ for four ranks.

\lab{Bounding the outside rows.} For any lottery supported on the three names with probabilities at most $.73$, the row payoff of every outsider is at most
\begin{equation}\label{eq:outrow}
               f_1+\tfrac12 f_2+\tfrac{.73}{3}(1-f_1-f_2)<h .
\end{equation}
On a ballot beginning with two active names, at most one active name can be below the outsider. On the other two classes use the reciprocal of the earliest possible rank. For full rankings, check the two intercepts of~\eqref{eq:freq} with $\varepsilon=\gamma-h$ and the origin. For four places use $f<.022$.

\lab{A useful cap.} Let $B=A_{SS}$. Restricting the defender in this three-by-three game to probabilities at most $.73$ leaves its value at most $\max\{\val(B),.27\}$. Otherwise take a saddle point of the constrained game. The cap must bind, since an interior point relative to the cap can move toward any better unrestricted strategy. The row corresponding to a probability of $.73$ pays at most $.27$. The maximizing distribution therefore uses at most two rivals.

For any such distribution, playing the same probabilities costs at most their product on every order. If one exceeds $.73$, place $.73$ on that name and $.27$ on the other. Either ordering then costs at most $.27$, also when the second rival has zero weight. If both are unreported, the two directed terms have coefficient $1/5$ each, so the same bounds hold. This contradicts the assumed value.

\lab{Projection.} Delete all outsiders and close the gaps in the ranks. On four-place ballots, first complete the unreported active names in uniformly random order. Let $\bar A$ be the average matrix of the resulting three-name profile. Then $\bar A\ge B$ entrywise. This is immediate for a reported rival. With two active names omitted, their mutual entries after projection are $1/4$ in each direction. With three omitted they are $5/12$. Both dominate $1/5$. On any ballot whose first two names are active, projection leaves the entire three-by-three submatrix unchanged.

\subsection{Solving the observed profile}
\begin{proof}[Proof of Theorem~\ref{thm:structure}]
If $\val(B)<\loss(\sigma)$, the cap argument gives a lottery on $S$ paying strictly less than $\loss(\sigma)$ on every active row. By~\eqref{eq:outrow} this lottery also pays strictly less on every outside row, a contradiction. Thus $\val(B)\ge\loss(\sigma)$.

For the reverse inequality, take an optimal rival lottery for $B$. Projection gives $\bar A\ge B$. This same rival lottery thus guarantees at least $h$ in the projected profile. Applying Lemma~\ref{lem:loc} on those three names shows that each rival probability exceeds $.22$.

On every original ballot with two active names first, an outsider as winner pays at least $.22+.22/2$ against this rival lottery. Hence every outside column pays at least
\[
               (1-f_1-f_2)\cdot .33>\tfrac78\cdot.33>\gamma .
\]
The projected game has value at most $\gamma$ by Lemma~\ref{lem:single}, hence so does $B$. It follows that the rival lottery guarantees $\val(B)$ in the full game, and every optimal response has zero weight outside $S$.

\lab{Uniqueness.} In any three-name game of this form with value $V>1/4$, every optimal rival lottery is positive by the two-rival product bound above. An extreme optimal rival lottery $q'$ must equalize all three columns. Indeed the linear program in the two free probabilities and the value requires three independent active constraints at a vertex. The matrix $B$ is invertible. Otherwise take a nonzero left null vector. A small perturbation of $q'$ along it, followed by normalization, improves the positive value if the vector has nonzero sum. If the sum is zero, move until a coordinate vanishes, also impossible.

Thus $q'^\top B=V\one^\top$, and any optimal $p$ satisfies $Bp=V\one$ by positivity of $q'$. This gives the adjugate formulas and uniqueness. If $p_j=0$, the row vector $e_j^\top B^{-1}$ has sum zero. Moving $q'$ in that direction until a probability vanishes preserves the column lower bounds, again impossible.

Finally, each active row pays at least $h$. Whenever the first two names are active and that row's name is absent from them, it pays zero against $p$. Thus each active name appears in the first two places on a fraction at least $h-f_1-f_2>1/8$. All outsiders fall below that threshold. This identifies $S$ directly from the ballots.
\end{proof}

\subsection{Stability of the three ballot frequencies}
Write $\mu_*$ for the distribution on $ACB,BCA,CBA$ obtained in Section~\ref{sec:core}. The first two places determine the projected order on each of these ballots. The next result gives a quantitative converse to the construction of $\mu_*$.

\begin{theorem}[Stability]\label{thm:stab}
For either full or four-place ballots with sufficiently small $\varepsilon=\gamma-\loss(\sigma)$, three names can be labeled $A,B,C$ so that the mass $\eta$ of ballots starting with none of $AC,BC,CB$ is $O(\varepsilon)$. The conditional frequency vector $z$ of those three pairs on the remaining ballots satisfies
\[
                       \|z-\mu_*\|=O(\sqrt{\varepsilon}).
\]
Conversely, for any such labeling with $\eta$ and $\|z-\mu_*\|$ sufficiently small,
\[
              \gamma-\loss(\sigma)=O\big(\eta+\|z-\mu_*\|^2\big).
\]
All constants are independent of the candidate and voter counts.
\end{theorem}
\begin{proof}
Use Theorem~\ref{thm:structure} and sort its three names by their optimal rival probabilities $q'$ in $B$. These probabilities exceed $.22$. The lottery $p(q')=x/Z$ bounds each projected ballot by $F(q')=D/Z$ from Lemma~\ref{lem:core}. Since $\bar A\ge B$,
\[
             \gamma-\varepsilon\ \le\ q'^\top\bar A p(q')\ \le\ F(q')\ \le\ \gamma .
\]
In the coordinates $u,v$ of Lemma~\ref{lem:root}, put $v_\gamma(u)$ equal to the vertex of the quadratic in $v$ there. Completing the square gives
\[
   36Z(\gamma-F)=(7-u)(v-v_\gamma(u))^2-\frac{9H_\gamma(u)}{4(7-u)} .
\]
The quartic $H_\gamma$ has maximum zero, and its second derivative is bounded above by a negative constant on $[0,.34]$. The vertex function has bounded derivative. Hence $q'=q_*+O(\sqrt{\varepsilon})$.

At $q_*$ the three orders outside $ACB,BCA,CBA$ have strictly smaller payoff against $p(q_*)$ by the strict ratio comparisons in Lemma~\ref{lem:core}. By continuity this gap is bounded below by a positive constant near $q_*$. Their total projected mass is therefore $O(\varepsilon)$. Together with~\eqref{eq:freq} or~\eqref{eq:freq4} this proves the assertion on $\eta$.

Each column of $q'^\top\bar A$ is at least $\gamma-\varepsilon$. Their average under $p(q')$ is at most $\gamma$, and the three averaging weights are bounded away from zero near $q_*$. Thus each column is $\gamma+O(\varepsilon)$. Removing the exceptional ballots and conditioning changes each by $O(\eta)$, so
\[
                        z^\top X(q')=\gamma\one^\top+O(\varepsilon).
\]
The matrix $X(q_*)$ is invertible and $\mu_*^\top X(q_*)=\gamma\one^\top$. Smoothness of the inverse gives the claimed bound on $z$.

Conversely the three-name game on the three specified orders has value $\gamma-O(\|z-\mu_*\|^2)$ by the argument of Proposition~\ref{prop:round}. Its rival lottery stays above $.22$ in each coordinate locally. On every retained ballot any outside winner therefore costs at least $.33$ against this lottery. Restoring the exceptional ballots reduces the guaranteed payoff by at most $\eta$, since every payoff is nonnegative and at most one.
\end{proof}

In particular the weighted profiles attaining $\gamma$ are precisely those with the indicated three initial pairs in proportions $\mu_*$, up to relabeling. Positions below the first two may be filled arbitrarily. For equal-weight voters a maximizing full profile has $\varepsilon=O(n^{-2})$, so the number of exceptional ballots is $O(1/n)$ and eventually zero. Each of the three counts then differs from its limiting proportion times $n$ by only $O(1)$.

\section{Every finite electorate size}\label{sec:finite}
Projecting onto three names means removing all others from every ballot and closing the gaps in ranks. This differs from taking the submatrix in Theorem~\ref{thm:structure}, where those gaps remain in the denominators.

\begin{corollary}\label{cor:finite}
For $n=3$ or $n\ge5$ and any $m\ge3$, a full profile is worst possible exactly when there is a fixed set of three candidates containing the first two names on every ballot and their projected profile is worst possible on three names.
\end{corollary}
\begin{proof}
As shown below, $R_{n,3}\ge h$ at these sizes. Appending extra names at the bottom cannot reduce the value, since each new column dominates every old column on the original rows. Thus $R_{n,m}\ge R_{n,3}$. For a maximizing profile apply Theorem~\ref{thm:structure}. Projection can only increase the entries of $B$, proving the reverse inequality. It strictly increases at least one entry if any outsider appears in the first two places, since at least one active name with another active name below it then moves up. A strict increase is impossible at equality. Multiply by the positive optimal rival lottery of $B$ on the left and the positive optimal response of the projected game on the right. The former guarantees the original value. The latter bounds the increased payoff by that same value.

Conversely, suppose each ballot begins with two of the three names and the projected game is worst possible. Then $B$ equals its projected matrix. The projected optimal rival lottery has weights above $.22$ by Lemma~\ref{lem:loc}. It gives a payoff above $\gamma$ against every outside column. This proves the reverse implication.
\end{proof}

\lab{A finite formula.} For $n\ge3$ enumerate the $\binom{n+5}{5}$ nonnegative count vectors of sum $n$ on three names. Use the six orders $ABC,ACB,BAC,BCA,CAB,CBA$. For each matrix $A$ put
\[
               y=\adj(A)^\top\one,\qquad Z=\one^\top y .
\]
Keep $\det(A)/Z$ if $Z\ne0$ and $y/Z$ is a probability vector. Every retained number is a lower bound from a rival lottery equalizing all columns. The largest is exact since at values above $1/4$ the uniqueness argument gives such a lottery. The four-voter example below also exceeds $1/4$.

\subsection{Integer profiles close to the bound}
For multiples of three use equal numbers of $ABC,BCA,CAB$ to obtain $5/18$. Let $k=(1,0,0,1,1,0)$ be one such cycle. For the other two residue classes use
\[
 \begin{array}{ll}
     n=5+3t:& (2,0,1,0,0,2)+tk,\\
     n=7+3t:& (2,1,0,2,0,2)+tk,\qquad t=0,1,\ldots .
 \end{array}
\]
For these profiles let $M=nA$, $y=\adj(M)^\top\one$ and $Z=\one^\top y$. The entries of $4y$ are $7t^2\one$ plus respectively
\[
 (20t+16,19t+16,22t+20)^\top,\quad
 (31t+36,28t+30,30t+36)^\top .
\]
Direct expansion gives
\[
   520(\det M-hnZ)=
    \begin{cases}
      t(7t^2+32t+44),& n=5+3t,\\
      7t^3+46t^2+96t+36,& n=7+3t .
    \end{cases}
\]
The lottery $y/Z$ therefore guarantees at least $h$. This completes the lower bounds used in Corollary~\ref{cor:finite}.

\begin{table}[htbp]\centering\small
\begin{tabular}{rrrl}
\toprule
Voters & Worst loss & Decimal & One maximizing count vector\\
\midrule
 3 & $5/18$ & $.277778$ & $(0,1,1,0,0,1)$\\
 4 & $3/11$ & $.272727$ & $(1,1,0,1,0,1)$\\
 5 & $18/65$ & $.276923$ & $(0,2,0,2,0,1)$\\
 7 & $33/119$ & $.277311$ & $(1,2,0,2,0,2)$\\
10 & $32/115$ & $.278261$ & $(0,4,0,4,1,1)$\\
20 & $32/115$ & $.278261$ & $(0,8,0,8,2,2)$\\
100 & $1161/4172$ & $.278284$ & $(0,43,0,37,0,20)$\\
\bottomrule
\end{tabular}
\caption{Worst full-ranking profiles with any $m\ge3$. The counts refer to $ABC$, $ACB$, $BAC$, $BCA$, $CAB$ and $CBA$ in that order. The \href{\repo/blob/dc1bdd71e44e04676be4f9ba68a68dd8b738233c/checks/additive_counts.cpp}{enumeration} sorts first-choice counts by relabeling the candidates. The \href{\repo/blob/dc1bdd71e44e04676be4f9ba68a68dd8b738233c/results/additive.csv}{complete table} gives exact fractions through 100 voters.}
\end{table}

\subsection{Full rankings with one, two or four voters}
With one voter choose the favorite. With two voters choose each favorite with probability $1/2$. When the favorites differ, a rival who is one of them costs at most $1/2$ on that voter's ballot and zero on the other. Any other rival costs at most $1/4$ on each. The worst loss is $1/4$, attained by opposing rankings on two names with all other names below them. For two candidates the optimal lottery uses the vote shares~\cite[Claim~3.4]{kk}. The profile value is their product, hence $R_{n,2}=\lfloor n^2/4\rfloor/n^2$.

For four voters the count vector $(1,0,1,0,1,1)$ gives $3/11$, with rival weights $(4,4,3)/11$ and winning probabilities $(3,3,5)/11$. Appendix~\ref{sec:four} proves the upper bound for arbitrary candidate counts. This concludes the proof of $R_{n,m}=R_{n,3}$ for all $n$ and $m\ge3$.

\subsection{When do four ranks preserve the finite maximum?}
Consider the four prefixes on six candidates given by
\[
             ABEF,\qquad BCEF,\qquad CDEF,\qquad DAEF .
\]
Both players use the uniform lottery on $A,B,C,D$. Each of these four rows and columns has average payoff
\[
          \tfrac14\left(\tfrac34+\tfrac14+\tfrac1{20}+\tfrac1{20}\right)
             =\tfrac{11}{40}.
\]
The remaining two columns pay $3/8$ each, and the remaining rows pay $1/6$ and $1/8$. Thus the value is $11/40>3/11$. This gap results from uncertainty about the two unreported names on each ballot.

For larger electorates the key comparison is between the $O(n^{-2})$ cost of rounding a three-name profile and the cost of even one ballot with an outsider in the first two positions.

\begin{lemma}\label{lem:finitegap}
For $n\ge35$,
\[
             R_{n,3}>h_4,\qquad n(\gamma-R_{n,3})<.0043<\gamma-.274 .
\]
\end{lemma}
\begin{proof}
We first give a uniform rounding estimate for $n\ge256$. Let $a,b,c$ with $c=1-a-b$ be the frequencies of the orders $ACB,BCA,CBA$, respectively. The matrix in~\eqref{eq:regret} is
\[
 M=\begin{pmatrix}
 0 & a & a\\
 b+c/2 & 0 & b\\
 c+b/2 & c+a/2 & 0
 \end{pmatrix}.
\]
In particular the second-place contributions of $C$ come from $BCA$ against $A$ and from $ACB$ against $B$. Put $y=\adj(M)^\top\one$, $Z=\one^\top y$ and $D=\det M$. Then
\begin{align*}
 4y&=(a^2-ab-3a+2,\ 2a(2-a-2b),\ 4ab)^\top,\\
 4Z&=2+ac,\\
 4D&=a(a^2-3ab-3a-4b^2+4b+2).
\end{align*}
On $[.42,.45]\times[.36,.39]$, all coordinates of $y$ are positive and $Z>1/2$. The rival lottery $y/Z$ guarantees $D/Z$. The function $G=\gamma Z-D$ is therefore nonnegative. It vanishes at the first two coordinates of $\mu_*$, which lie in $(.43,.44)\times(.37,.38)$ by Lemma~\ref{lem:root}. Hence its gradient vanishes there. The Hessian is
\[
 \nabla^2 G=
 \begin{pmatrix}(3-3a+3b-\gamma)/2&(6a+8b-\gamma-4)/4\\
 (6a+8b-\gamma-4)/4&2a\end{pmatrix}.
\]
The sum of the absolute values of the four entries is less than $4$ throughout the rectangle. Round the first two coordinates independently to the nearest multiples of $1/n$. Each changes by at most $1/(2n)$ and stays in the rectangle. Taylor's theorem gives $G\le 1/(2n^2)$, hence $\gamma-D/Z\le1/n^2$. This proves both inequalities for $n\ge256$.

For $35\le n<256$ it suffices to exhibit one feasible rival lottery at each size. Here is the complete finite check. Put $u=\lfloor .4326 n\rfloor$ and $v=\lfloor .3726 n\rfloor$. Form the six counts
\[
 (j,i-j,0,l,k,n-i-l-k),\quad
 i-u,l-v\in\{-1,0,1,2\},\quad j\in\{0,1\},\quad k\in\{0,1,2\}.
\]
Apply the finite formula above to each vector. At every size at least one retained value $V$ satisfies $V>h_4$ and $n(.27830159364469010-V)<.0043$. The test uses at most $96$ count vectors per size and is implemented in \texttt{check\_four\_ranks}.
\end{proof}

\begin{proof}[Four ranks in Theorem~\ref{thm:sharp}]
The sharp bound for three ranks is proved separately in Section~\ref{sec:short}.
Take a maximizing four-place profile with $n\ge35$ and $m\ge3$. Its value is at least $R_{n,3}$ by monotonicity and the full-ranking result. By Lemma~\ref{lem:finitegap} its value exceeds $h_4$, so Theorem~\ref{thm:structure} applies. By~\eqref{eq:freq4}, $nf<1$, so no outsider occurs in the first two positions. Consequently $B$ is the matrix of the three-name profile determined by those two positions on every ballot. That profile has exactly $n$ voters and value at most $R_{n,3}$. Since the original value is $\val(B)$, equality follows. In particular, for these sizes the maximizing four-place profiles are precisely the truncations of maximizing full profiles.
\end{proof}

\section{Shorter ballots}\label{sec:short}
In computing $C_s$ we may take $m$ arbitrarily large. Append new names to fill unused places on each ballot. On the original rows every new column dominates every old one.

\begin{theorem}[Length of the ballot]\label{thm:short}
The universal guarantees are
\[
          C_1=\tfrac12,\qquad C_2=\tfrac13,\qquad
          C_3=\tfrac27,\qquad
          C_s=\gamma\quad(s\ge4).
\]
The three-place maximum is attained with three voters and five names.
\end{theorem}

\lab{A general lower bound and the first-choice case.} For every $s$ take all ordered prefixes equally often. Against uniform rival weights a fixed column pays at least $(1-s/m)(m-s-1)/(m(s+1))$ from unlisted pairs alone, tending to $1/(s+1)$. For $s=1$ use $p=q$ in the single-ballot game. Each unordered pair $i,j$ contributes $q_iq_j$, whether or not it includes the favorite. Thus the payoff is $(1-\sum_i q_i^2)/2\le(1-1/m)/2$. Uniform favorites and uniform rival weights give equality against every column, recovering the fixed-$m$ bound of Kahng and Kehne~\cite[Theorem~3.7 and Claim~3.8]{kk}.

\subsection{A response for two places}
For the matching upper bound choose $a$ so the following response probabilities sum to one.
\begin{equation}\label{eq:two}
             p_i=\max\{q_i/2,\ 2q_i-a\}.
\end{equation}
As $a$ runs from zero to two, the sum falls continuously from two to $1/2$, strictly until it reaches $1/2$. Write $H$ for the indices using the second expression, $k=|H|$ and $r=\sum_{i\in H}q_i$. Normalization gives $ka=(3r-1)/2$ with $k\ge1$.

The response satisfies
\[
 I=q^\top p\ge 2r^2/k-ar=(r^2+r)/(2k)\ge a,
\]
by Cauchy--Schwarz and $(1-r)^2\ge0$. For a ballot reporting two names in order, write $x,y$ for their rival weights and $P,Q$ for their response weights. Including the term for unlisted pairs gives
\begin{align*}
 3L&=3x(1-P)+\tfrac32 y(1-P-Q)\\
   &\qquad +(1-x-y)(1-P-Q)-I+xP+yQ,\\
 1-3L&=(I-a)+(P-2x+a)+(Q-y/2)+(x+y/2)(P-Q).
\end{align*}
The first three terms in the last line are nonnegative. When $x\ge y$ the last one is also nonnegative. Otherwise the middle two sum to at least $3(y-x)/2$ by using $P\ge x/2$ and $Q\ge2y-a$. The last term costs at most this much, since $Q-P\le2(y-x)$ and $x+y/2\le3/4$ for $x<y$, $x+y\le1$. Thus $L\le1/3$ for every ballot. As with four places, the actual voting rule uses the profile program.

\subsection{Three places and the form of equality}\label{sec:three}

The example in Section~\ref{sec:model} is sharp. In fact, one can read off every case of equality from the first two ranks and the set of possible third choices.

\begin{theorem}\label{thm:three}
For three reported places the sharp bound is $2/7$. Equality holds precisely when there are four distinct names $A,B,C,D$ such that every ballot has the form
\[
                        ADX,\qquad BDX,\qquad CDX,
\]
with the three types equally frequent and $X$ any name outside the four, possibly different on each ballot. If loss is at least $2/7-\varepsilon$ for sufficiently small $\varepsilon$, the three frequencies are each $1/3+O(\sqrt\varepsilon)$ after relabeling, uniformly in the number of candidates.
\end{theorem}

Why are three places different? In the example, whichever of the three favorites wins, two voters leave that name unranked. On each such ballot another unranked favorite can be placed fourth, ahead of the winner. Reporting rank four would resolve this particular comparison. Three places can therefore give a larger loss than the most difficult full rankings, even with a unanimous second choice.

Here is the idea of the upper bound. As in the full-ranking problem, subtracting a common threshold from scaled rival weights works outside a few cases. This time the difficult range has four to eight active names. On that range we interpolate a response to the rival lottery. Interpolating the winning probabilities themselves would impose a normalization at every interpolation point. Instead we fit nonnegative weights and normalize once at the end. This makes the inequalities for the response linear in the unknown coefficients. The calculation is a finite, computer-assisted proof.

\begin{lemma}\label{lem:three}
Write $b=2/7$ and $\bar q=(2,2,2,1,0,\ldots)/7$. For any sorted rival lottery $q$ there is a response $p$ such that on every three-place ballot
\[
                       L_\pi(q,p)\le b-c\|q-\bar q\|_1^2
\]
for an absolute $c>0$. Zero coordinates can be appended to compare the two vectors.
\end{lemma}
Appendix~\ref{sec:bern} gives the proof and the integer certificate. The election rule itself is still the linear program of Proposition~\ref{prop:game}.

\begin{proof}[Proof of Theorem~\ref{thm:three}]
For $m\le4$ the first three ranks determine the complete order, so the loss is at most $\gamma<2/7$. Suppose $m\ge5$ and take an optimal rival lottery in the profile game, sorting by relabeling. The lemma gives the upper bound and, within $\varepsilon$ of equality, $\|q-\bar q\|_1=O(\sqrt\varepsilon)$. Name the first four candidates $A,B,C,D$. Against $\bar q$ the response with weights $(13,13,13,3)/42$ on these names gives at most $b$ on each ballot, with equality exactly for the three displayed types. This is a finite check using~\eqref{eq:omitted}. Replace all names outside the four by distinct placeholders in order of appearance. It suffices to test the $7\cdot6\cdot5$ ordered triples on the four names and three placeholders.

The smallest gap among all other types for this response is $1/84$. Replacing $\bar q$ by $q$ changes any payoff by at most $\|q-\bar q\|_1$. Consequently the fraction of other ballots is $O(\sqrt\varepsilon)$. For a fixed winner $i$ among the three favorites, its column against $\bar q$ pays zero when it heads a displayed type and $3/7$ on either of the other two. Every column against $q$ pays at least $b-\varepsilon$ on average. Hence each displayed type has frequency at most $1/3+O(\sqrt\varepsilon)$. Their sum gives the matching lower bounds. At exact equality this forces the asserted profile, and the lower bound in Section~\ref{sec:model} works for any choices of $X$.
\end{proof}

\subsection{Whole voters with three places}

For finitely many voters there is a small qualification to the equal-frequency construction. With two votes left over, the worst election eventually uses one vote that breaks the consensus on second place. Let $R^{(3)}_{n,m}$ denote the largest loss for three reported places.

\begin{theorem}\label{thm:threefinite}
For $m\ge5$ and all sufficiently large $n=3t+r$, $0\le r\le2$, start with $t$ copies each of $ADX,BDX,CDX$. If $r=1$ add $CDX$. If $r=2$ add $CDX$ and $BAX$. The resulting profiles, up to relabeling and arbitrary choices of outside names $X$, are exactly the maximizers. Uniformly in $m$,
\[
 \frac27-R^{(3)}_{n,m}=
 \begin{cases}
 0 & r=0,\\[2pt]
 \displaystyle\frac{108}{7(35n^2+14n+5)} & r=1,\\[6pt]
 \displaystyle\frac{3(1205n^2-164n+287)}
 {56n(5n-1)(35n^2+7n+8)} & r=2 .
 \end{cases}
\]
The case $r=0$ holds for every positive $t$.
\end{theorem}

Appendix~\ref{sec:threefinite} proves the theorem. In particular the square-root scale of the frequency bound in Theorem~\ref{thm:three} is sharp. Together with the general lower bound for one and two places and monotonicity beyond four places, this completes Theorem~\ref{thm:short}.

\section{Scope and computation}\label{sec:tools}
The unit budget is substantive. A voter equally pleased by five candidates can assign at most one fifth of a unit to each. A bound of one on each utility separately would allow all five to receive one. The reciprocal-rank argument depends on the total budget. The model also assumes that reported orders agree with utilities. The guarantees describe expected loss under the winner lottery in the worst compatible election. A claim about typical welfare would require additional information about preferences.

\lab{Reproducibility.} The finite calculations in the proofs use rational arithmetic. The ancillary files include the code and the table of finite profiles. The \href{\code}{Python checker} implements the coefficient and quadratic tests, the bounds for finite electorates, and the four-voter enumeration. It requires only the standard library. In the source distribution, \texttt{anc/checks/} contains the certificate \texttt{three.json} and the programs \texttt{three.py} and \texttt{three\_finite.py}. They verify the three-rank certificate and the whole-voter calculations, respectively. The optional numerical implementation of Algorithm~1 uses SciPy. The separate \href{\repo/blob/dc1bdd71e44e04676be4f9ba68a68dd8b738233c/checks/additive_counts.cpp}{C++ enumeration} computes \href{\repo/blob/dc1bdd71e44e04676be4f9ba68a68dd8b738233c/results/additive.csv}{maximizing profiles through 100 voters}. The stated inequalities use exact values or enclosing rational endpoints. Numerical approximations are included for interpretation.

\lab{AI contribution and verification.} Joshua Nunley posed the broader question of optimizing over classes of voting methods and directed the research. OpenAI Codex identified the additive-distortion problem in the literature, developed the mathematical arguments, wrote and ran the verification programs, and generated the text of this manuscript. The calculations check specified algebraic identities and finite cases. They do not constitute a formal verification of the proofs. A separate Codex session reviewed the first version without the preceding research discussion. A further Codex session independently reconstructed the three-rank certificate tests and checked the finite-electorate calculations in this revision. Independent human verification of the proofs remains outstanding.

\appendix

\section{Calculations for the first response}\label{sec:aff}
We prove Lemma~\ref{lem:loc}, using the response~\eqref{eq:first}. Throughout the calculation $p$ is held fixed while inactive $t_i$ vary over $[0,\lambda]$. The active $t_i$ are fixed at $\lambda$, so the response to each resulting $q$ is still $p$.
\subsection{Full rankings}

For any fixed order, a maximum over the inactive $t_i$ occurs at endpoints since the ratio is linear fractional in each. Delete names with $p_i=t_i=0$. This can only improve the payoff by reducing denominators of later terms. For the $d$ remaining positions write $R_i=\sum_{j\ge i}p_j$. The quantity to bound is
\[
       F_d(p)=\frac{Q+\lambda\sum_{i=2}^d R_i/(i-1)}{1+d\lambda},
       \qquad Q=\sum_{i=1}^d p_i R_{i+1}/i ,
\]
where $R_{d+1}=0$. The identity $2p_i R_{i+1}=R_i^2-R_{i+1}^2-p_i^2$ gives
\[
              2Q=1-\sum_{i=1}^d p_i^2/i
                         -\sum_{i=2}^d R_i^2/[i(i-1)] .
\]
In particular the optimization on each simplex is strictly concave.

Equating the first derivatives on the simplex gives the following maxima.
\begin{center}
\begin{tabular}{rrr}
\toprule
$d$ & $\max F_d$ & Approximation\\
\midrule
1 & 0 & 0\\
2 & $196/775$ & $.252903$\\
3 & $1661/5950$ & $.279160$\\
4 & $17267/62900$ & $.274515$\\
5 & $55073/209000$ & $.263507$\\
\bottomrule
\end{tabular}
\end{center}
With $d\ge6$, keep the terms in $p_1,p_2,R_2,R_3$ and discard the negative squares of $p_i$ for $i\ge3$. In the numerator the part through $R_3$ then has maximum $683/1625$, at $p_1=92/325$, $p_2=29/325$. Each later pair
\[
          \lambda R_i/(i-1)-R_i^2/[2i(i-1)]
\]
is at most $\lambda^2 i/[2(i-1)]\le 2\lambda^2/3$. Therefore
\[
         F_d\le \frac{683/1625+(d-3)2\lambda^2/3}{1+d\lambda}<.262 .
\]
Only $d=3$ remains. Fixing the indicated coordinate at $z$ and maximizing over the other two subject only to their sum gives the upper bounds
\[
\begin{array}{ll}
 p_1=z:&(-4375z^2+3000z+1384)/6800,\\
 p_2=z:&(-4375z^2+2350z+3481)/13600,\\
 p_3=z:&(-4375z^2+3400z+3136)/13600 .
\end{array}
\]
Each is less than $h$ outside $.22<(z+\lambda)/(1+3\lambda)<.44$, including the endpoints. Thus all three positions are active, giving the required interval. Each other normalized rival weight is at most $\lambda/(1+3\lambda)=3/34$.
\subsection{Four-place ballots}
Now suppose four ranks are observed, with $m>4$. The payoff for the unlisted names $U$ is
\[
                  \frac15\sum_{i\in U} q_i\sum_{j\in U\setminus\{i\}}p_j .
\]
It is added to the usual terms for ranks one through four. Use the first response~\eqref{eq:first}. As before, maximize over the endpoints for inactive weights. An inactive name in $U$ contributes at most $1/5$ per unit of its weight, so one can set that weight to zero when testing a bound above $1/5$. Move zero-weight reported names to the end of the prefix, preserving the order of the others and keeping $U$ fixed. This can only increase the payoff.

There are now $g\le4$ retained names in the prefix, each with $t_i=\lambda$. Let $\ell$ be the number of active omitted names, of total response mass $P$. When $\ell=0$ we have just $F_g$. Otherwise the payoff is bounded by
\begin{equation}\label{eq:tail}
      \frac{\displaystyle\sum_{i=1}^g(p_i+\lambda)
             (1-p_1-\cdots-p_i)/i+
             \frac15\left[(1-1/\ell)P^2+\lambda(\ell-1)P\right]}
           {1+\lambda(g+\ell)} .
\end{equation}
Indeed the sum of squares of the $\ell$ masses is at least $P^2/\ell$. The variables $p_1,\ldots,p_g,P$ are nonnegative and sum to one.

For $\ell\ge5$, increasing $\ell$ by one increases the numerator by at most $1/150+\lambda/5<h_4\lambda$. It suffices to check $\ell\le5$ for a bound of $h_4$. The maxima below are rounded up to five decimal places. The marked case is the three-position quadratic $F_3$. The entry rounded up to $.27821$ is strictly smaller than $h_4$, since its exact value is $34741/124875$.
\begin{center}\small
\begin{tabular}{rrrrrr}
\toprule
$g\backslash\ell$ & 1&2&3&4&5\\
\midrule
0 & .00000 & .10000 & .13334 & .15000 & .16000\\
1 & .25291 & .26731 & .26590 & .26119 & .25586\\
2 & $F_3$ & .27821 & .27334 & .26815 & .26336\\
3 & .27452 & .27175 & .26987 & .26683 & .26298\\
4 & .26351 & .26345 & .26414 & .26226 & .25924\\
\bottomrule
\end{tabular}
\end{center}

For completeness the \href{\code}{check} takes each nonempty subset of coordinates as the support. Write the numerator as $p^\top H p/2+d^\top p$ on the simplex, appending $P$ as the last coordinate. In the first sum use $\sum_{j>i}p_j$ for the remaining mass. On each support solve $Hp+d=\mu\one$ and $\sum p_i=1$, restricted to that support. Keep nonnegative solutions and take the largest value over all supports. A singular consistent system has a line of stationary solutions with constant value, so its maximum also occurs on a smaller face. This justifies skipping singular systems.

If the payoff reaches $h_4$, the only possibilities are $g=3,\ell=0$ and $g=2,\ell=1$. In both, $F_3$ applies and the same coordinate bounds show that all three names are active. The case $m\le4$ already follows from the full-ranking calculation. This proves Lemma~\ref{lem:loc}.

\section{Checking early outsiders}\label{sec:extra}
We complete Lemma~\ref{lem:outside}. Recall the normalization in that lemma. The active rival weights $(a,b,c)$ sum to one, every outsider weight lies in $[0,T]$ with $T=3/34$, and $p$ is $x/Z$ on the three active names. The denominator for the original payoff includes the factor one plus the sum of outsider weights.

\subsection{Why four positions suffice for this calculation}
For full orders, an outsider in position five or later contributes at most $1/5$ per unit of weight. To test a bound above $1/5$ we may set these weights to zero and delete those names, moving any later active names forward. More explicitly, subtract the proposed bound times the denominator from the numerator. The deleted terms have nonpositive net contribution, and the retained terms can only increase. For four-place ballots the same argument sets all omitted outsider weights to zero, leaving the omitted active names in place.

For a four-place ballot with at most one active name omitted, the resulting payoff agrees with a full completion that puts that name first among those omitted. It remains to check full orders with an early outsider and four-place ballots with at most one active name \emph{reported}. In all cases the numerator minus the proposed bound times the denominator is affine in each remaining outsider weight. Thus we only need weights $0,T$.

\subsection{A coefficient certificate}
Fix a permutation of the three active names. Encode the first four places by a word on $\{A,0,T\}$, where $A$ uses the next active name in the permutation and the other symbols are outsider weights. Pad a short full order by zeros. In the full case append unused active names in permutation order. In the truncated case let $U$ consist of those unused names.

Write $r_j$ for the rival weight in position $j$ and $z_j$ for the corresponding entry of $x$, zero on outsiders. Let $k$ count the symbols $T$. For a proposed bound $b_0$, compute
\begin{equation}\label{eq:cubic}
 G=\sum_{j}\frac{r_j}{j}\left(Z-\sum_{i\le j}z_i\right)
  +\frac15\sum_{i\in U}q'_i\sum_{j\in U\setminus\{i\}}x_j
  -b_0(1+kT)Z ,
\end{equation}
where $q'=(a,b,c)$. The first sum includes appended names for a full ranking, in which case $U$ is empty. For a prefix it runs only through the four reported places.

This is a polynomial of degree at most three. Use barycentric coordinates $s_1,s_2,s_3$ for the triangle with vertices
\[
      (1/3,1/3,1/3),\qquad (.56,.22,.22),\qquad (.39,.39,.22).
\]
The triangle contains every sorted triple with $c\ge .22$. Homogenize to degree $d$ by multiplying each term of degree $j$ by $(s_1+s_2+s_3)^{d-j}$. The largest coefficient in each case, across all words, all six permutations and all monomials, is as follows.
\begin{center}\small
\begin{tabular}{@{}lrrrr@{}}
\toprule
Words & Forms & $b_0$ & $d$ & Largest coefficient\\
\midrule
Full, position 1 outside &324& $.244$& 3 & $-43731/3400000$\\
Full, $A$ then outsider &108& $.267$& 5 & $-15569/22950000$\\
Prefix, at most one $A$ &288& $.274$& 4 & $-2427/6800000$\\
\bottomrule
\end{tabular}
\end{center}
For example, there are $2\cdot3^3$ words in the first row and $2^4+4\cdot2^3$ in the third. To reproduce the table one can expand~\eqref{eq:cubic} directly. Equivalently, for each integer triple $e\ge0$ with $\sum e_i=3$, evaluate $27G$ at barycentric coordinates $e/3$. Solve the ten linear equations for the ten coefficients of the homogeneous cubic, using monomials $s^\alpha$ of total degree three evaluated at $e$. Multiply by $(s_1+s_2+s_3)^{d-3}$ and take the largest coefficient. All entries use rational arithmetic. Negativity proves the desired inequalities because the coordinates are nonnegative and sum to one.

\clearpage
\section{The full-ranking bound with four voters}\label{sec:four}

Section~\ref{sec:finite} gives the lower bound $3/11$. Suppose a four-voter profile had higher value. Take an optimal rival lottery and the first response of Appendix~\ref{sec:aff}. The number $k$ of active candidates must be three or four. Indeed $\max F_d<3/11$ for $d\notin\{3,4\}$, and with a zero coordinate the maximum for $d=3,4$ is below $.27$.

\lab{Counting early outsiders.} The same quadratic maximizations bound the first response as follows.
\begin{center}
\begin{tabular}{rccc}
\toprule
$k$ & Any order & Outsider in first two & Outsider first\\
\midrule
3 & $1661/5950$ & $10833/40700$ & $1/4$\\
4 & $17267/62900$ & $55073/209000$ & $55073/209000$\\
\bottomrule
\end{tabular}
\end{center}

To check the third column, keep the first outsider at its original place $j=1$ or $2$. At $j=1$ raise $t_1$ to $\lambda$ since its payoff coefficient is one. At $j=2$ maximize at either endpoint. If $t_2=0$ and another outsider has positive weight, move that weight here and delete the other occurrence. This increases its coefficient and advances the names that followed it. If no other outsider has weight, retain the zero in second place. After deleting other zero positions the cases with a positive weight at $j$ use $F_d$ with $p_j=0$ and $d\ge k+1$. For $d=4$, the maxima with a zero at $1$ or $2$ are $2019/9250$ and $10833/40700$ respectively. For $d\ge5$ the unrestricted bounds suffice. The one retained zero with $t_2=0$ uses $d=k+1$, omitting its $\lambda$ in both numerator and denominator. The maxima are $489/1870$ and $1311/5180$ for $k=3,4$ respectively.

For the last column with $k=3$ discard outsiders in position four and later when testing the bound $1/4$. If one or two positive outsiders remain, the first coordinate of $F_4$ or $F_5$ is zero, giving a maximum below $.22$. In the only remaining case the first three positions are outsiders. Only the first two active names can contribute. Their terms are $1/4$ and $2/5$ of the corresponding terms with the outsiders removed. Even using $1661/5950$ for that order, the payoff is at most
\[
             \frac{(2/5)(1661/5950)+(3/34)(1+1/2+1/3)}
                  {1+3(3/34)}<1/4.
\]
Averaging the table over four ballots, for $k=3$ no outsider can be first and at most one ballot can have an outsider second. For $k=4$ there can be no outsider in the first two places. Thus at most four distinct names occupy the first two places in all.

\lab{A finite check on four names.} Include all such names in a set of four and project onto that set. Append unused names if necessary. For a lottery supported on those four names the projected rows bound their original payoffs from above. Every outside rival gives at most
\[
           \frac1{12}\sum_{i=1}^4(1-p_{\text{first}(i)}-p_{\text{second}(i)}).
\]
Fix the first ballot by relabeling and enumerate the remaining three as a multiset of permutations. There are $\binom{26}{3}=2600$ cases. In each, all five bounds are at most $3/11$ for some lottery with denominator at most 24. Here is the complete finite test, implemented in \href{\code}{\texttt{check\_four}}.
\begin{enumerate}
\item Multiply the four projected rows and the fifth row above by 24 to obtain an integer matrix $M$.
\item For $d=1,\ldots,24$ and nonnegative integer vectors $w$ of length four summing to $d$, accept the case if $11Mw\le72d\one$.
\end{enumerate}
All cases are accepted, contradicting a value greater than $3/11$.

\section{A certificate for three reported places}\label{sec:bern}

We prove Lemma~\ref{lem:three}. The two files \texttt{three.py} and \texttt{three.json} give the verifier and integer data. All tests below use only rational or integer arithmetic. One can pad the candidate set with names of zero rival weight to have at least eight names. If fewer than three ranks were available, fill the remaining places with new names. Transfer all winning probability assigned to added names back to original names. Every original name was reported when padding added a reported name, so this transfer never increases the payoff on an original row.

\subsection{Restricting the number of active names}

Use~\eqref{eq:first} with $\lambda=1/12$ and call this initial response $p^0$. Write $k$ for the number of positive coordinates. Apply the argument preceding~\eqref{eq:tail} with three ranks and $1/4$ in place of $1/5$. After taking endpoints of the inactive weights and moving blanks to the end, suppose there are $g$ retained names and $\ell$ active unreported names. Let $S\subseteq\{1,\ldots,g\}$ be the active positions. Then $k=|S|+\ell$. With response coordinates $z_i$ on the retained names and remaining mass $P$, the upper bound is
\[
 \frac{\sum_{i=1}^g(z_i+\lambda)(1-\sum_{j\le i}z_j)/i
      +[(1-1/\ell)P^2+\lambda(\ell-1)P]/4}
      {1+\lambda(g+\ell)} .
\]
When $\ell=0$ drop the bracket and set $P=0$. Maximize over the simplex with $z_i=0$ off $S$ by the face calculation of Appendix~\ref{sec:aff}. For $0\le g\le3$ and $0\le\ell\le9$ the only maxima at least $b$ are as follows.
\[
\begin{array}{ccc}
g& \text{inactive positions} & \ell\\ \hline
2&\varnothing&2,3,4,5,6\\
2&\{2\}&3,4,5,6\\
3&\text{any subset of }\{2,3\}&4,5
\end{array}
\]
For $\ell\ge9$ a further name costs at most $1/(4\cdot9\cdot10)+\lambda/4<b\lambda$ in the numerator. Hence outside $4\le k\le8$ there is a uniform strict gap. Indeed for large $\ell$ the ratio is bounded by the larger of its bound at nine and the incremental slope divided by $\lambda$. The unreported inactive mass discarded in the calculation pays at most $1/4$ per unit and preserves a uniform gap. This proves the lemma there since $\|q-\bar q\|_1\le2$.

\subsection{Nine small convex hulls}

Suppose $4\le k\le8$. Retain $N=k+e$ names in sorted order, with $e=1$ for $k=4,5$ and $e=0$ otherwise. Let $\mu$ be their total rival mass. Divide all rival weights by $\mu$. Denote the resulting first $N$ weights by $x$ and bound each further weight by $h$. We take
\[
       h=x_{k+1}\quad(e=1),\qquad h=1/(12+k)\quad(e=0).
\]
To describe the possible pairs $(x,h)$ let $u_i$ be uniform on the first $i$ names. For $1\le i\le k$, $0\le s\le e$, use vertices
\[
 V_{is}=\left(\frac{12u_i+\one_{\{1,\ldots,k+s\}}}{12+k+s},
                \frac{s+1-e}{12+k+s}\right).
\]
The first component is a vector of length $N$. The sorted lottery $p^0$ is a mixture of $u_1,\ldots,u_k$ with weights $i(p^0_i-p^0_{i+1})$. Before renormalization, multiplying $p^0+t$ by 12 adds one on the first $k$ names and, for $e=1$, adds a number in $[0,1]$ on name $k+1$. Interpolate this last number between zero and one. To normalize the resulting mixture, multiply each coefficient by its vertex denominator $12+k+s$ and divide by the sum of the adjusted coefficients. The new coefficients are nonnegative and sum to one. The bound $h$ follows from the threshold and sorting.

We use the following subdivisions. In a list of vertices, splitting a segment replaces one endpoint by a point on that segment in one copy of the list and the other endpoint in another. The two resulting hulls cover the original hull by splitting the convex combination of the two endpoints.
\begin{itemize}
\item For $k=4$, split $V_{30}V_{40}$ at $Q=(\bar q,0)=(4V_{30}+3V_{40})/7$, with $\bar q$ restricted to the five retained names. In the hull omitting $V_{30}$ split $V_{10}V_{40}$ at $U=(V_{10}+3V_{40})/4$. In the resulting hull still containing $V_{40}$ split $V_{20}V_{40}$ at $W=(V_{20}+3V_{40})/4$.
\item For $k=5$, split $V_{40}V_{50}$ at its midpoint.
\item For $k=6,7,8$ use the entire hull.
\end{itemize}
The four hulls for $k=4$ all contain $Q,V_{11},V_{21},V_{31},V_{41}$. Their remaining triples, in file order, are
\[
 (V_{10},V_{20},V_{30}),\quad
 (V_{10},V_{20},U),\quad(U,V_{20},W),\quad(U,W,V_{40}).
\]
For $k=5$ first omit $V_{40}$, then $V_{50}$. Within each list use increasing order of $10i+s$, assigning $Q$ index zero and every other inserted point the index of the endpoint replaced.

\subsection{Verifying a response on an entire hull}

Fix a representation $(x,h)=\sum_a\theta_a V_a$ in one of these lists. For each unordered pair of indices, with repetitions, the file gives a nonnegative integer vector $w_{ad}=w_{da}$ of length $N$ in lexicographic order of the pairs. Every $w_{aa}$ has positive mass. Use winning weights
\[
                    w=\sum_{a,d}\theta_a\theta_d w_{ad}
\]
and divide by their sum. This response never selects an outside name. Neither the representation nor the response has to agree on the common boundary of two hulls.

To check a ballot, temporarily omit outside rivals absent from the three ranks. Each reported outside weight is between zero and $h$. For the inequality with the actual total rival mass on the right, it suffices by linearity to put each such weight at zero or at $h$. Move zeros to the end. Thus test every word of length at most three made from distinct retained names and repeated occurrences of a symbol for a fresh outside name of weight $h$. Pad with blanks. For such a word let $Q_a$ consist of the first component of $V_a$, extended by the indicated copies of its last coordinate and blank zeros. Extend the winning vectors by zeros. Define the bilinear expression
\[
             B_\pi(y,z)=b\|y\|_1\|z\|_1-y^\top M(\pi)z
\]
on nonnegative weights. For every unordered triple of indices and every test word the verifier checks
\begin{equation}\label{eq:bern}
 B_\pi(Q_a,w_{df})+B_\pi(Q_d,w_{af})+B_\pi(Q_f,w_{ad})\ \ge\ 0 .
\end{equation}
All three terms are included even when indices coincide. The following counts include every word, including the empty word.
\begin{center}
\begin{tabular}{rrrrr}
\toprule
$k$ & Hulls & Pairs per hull & Tests per hull & Equalities in file order\\
\midrule
4 &4&36&20,880&9, 72, 72, 72\\
5 &2&55&61,600&0, 0\\
6 &1&21&15,680&0\\
7 &1&28&35,616&0\\
8 &1&36&73,440&0\\
\bottomrule
\end{tabular}
\end{center}
For clarity, one way to reproduce each test is to form the sum of three outer products $Q_a w_{df}^\top+Q_d w_{af}^\top+Q_f w_{ad}^\top$. Multiply entries contributing at ranks one, two, three and unreported by $12,6,4,3$ respectively, counting only wins of the rival over the column and distinct unreported pairs. Seven times this weighted sum must be at most 24 times the sum of the original entries. A common denominator can be cleared from all rival vectors in the list. The integer data were found by numerical linear programming followed by rational adjustment. Only the displayed inequalities and positivity tests are used in the proof.

Choose three indices independently with probabilities $\theta$. The expectation of~\eqref{eq:bern} is three times the desired bilinear inequality. Moreover, every test is strict unless at least two of the three indices are $Q$. Put $\alpha=1-\theta_Q$, with $\theta_Q=0$ if $Q$ is absent. With probability at least $\alpha^2$ the first two draws both differ from $Q$. There are only finitely many tests, and the mass of $w$ is bounded above. Thus after normalization of $w$ the slack is at least a constant times $\alpha^2$ in the rescaled rival units. This holds also for intermediate outside weights by interpolation.

Return to the original weights. If $z$ is the mass of unreported outside rivals, the slack is at least $c_0\mu\alpha^2+(b-1/4)z$ for an absolute $c_0>0$. The reported outside mass is at most $3\mu h\le3\mu\alpha$, and $\|x-\bar q\|_1\le2\alpha$ on retained names. Hence
\[
 \|q-\bar q\|_1\le2\mu\alpha+2(1-\mu)\le8\mu\alpha+2z.
\]
Squaring gives $\|q-\bar q\|_1^2\le128\mu\alpha^2+8z$, proving Lemma~\ref{lem:three}.

\section{Rounding the three-place extremum}\label{sec:threefinite}

We prove Theorem~\ref{thm:threefinite}. Use the four names of Theorem~\ref{thm:three}. Call the three types $iDX$ ordinary, where $i$ is one of the three favorites. Allow two further kinds $iXY$ and $ijX$, where $j$ is a different favorite and $X,Y$ are distinct outside names. We first show that these twelve types suffice, then compare their integer counts. The program \texttt{three\_finite.py} checks the matrix identities and the small enumeration below.

\lab{Reduction to twelve types.} Write $B_0$ for the matrix on the four names under the equal mixture of ordinary types. Its upper left three-by-three block has zeros on the diagonal and $5/12$ elsewhere. Its last row and column have $1/3$ off the diagonal and zero on the diagonal. It is invertible, with the same equilibrium $\bar q$ on both sides, here restricted to four names. The outsider rows against $\bar q$ pay at most $4/21$ on each ordinary ballot, since a third-place outsider beats mass $4/7$ and an unreported one beats at most that mass at rate $1/4$. Outside columns against $\bar q$ pay at least $5/14$. These margins of $2/21$ and $1/14$ are uniform over the outside names. A fraction $\eta$ of arbitrary exceptional ballots changes any fixed expected row or column payoff by at most $\eta$. Thus throughout a fixed neighborhood of these three frequencies the full game is solved by its four-name matrix $B$, with value
\[
                      V(B)=1/(\one^\top B^{-1}\one).
\]
Indeed the normalized inverse row and column sums stay positive and continuous, and the outside inequalities stay strict uniformly in the field size.

The linear term of $V(B_0+E)$ is $\bar q^\top E\bar q$. It vanishes on perturbations among ordinary types. Rounding their counts as evenly as possible therefore gives value $b-O(n^{-2})$. By Theorem~\ref{thm:three}, a maximizing profile has ordinary frequencies $1/3+O(1/n)$ and only $O(1)$ other ballots. Against $\bar q$ on both sides the twelve types listed above pay exactly $b$ and every other type pays at most $b-1/147$, by the same finite prefix enumeration with this different response. The identities of the outside names have no effect on the four-name submatrix. A single other type would therefore cost order $1/n$ in the linear term, with a remainder of order $1/n^2$. This proves the reduction for all sufficiently large $n$.

\lab{Second-order cost.} Write $B=B_0+E/n$, so $E$ stays bounded. Since the linear term is zero, expanding the inverse gives
\[
                 b-V(B)=n^{-2}H+O(n^{-3}),\qquad
                 H=\bar q^\top E B_0^{-1}E\bar q.
\]
For a three-vector let $[v]$ denote subtraction of the mean from every entry. Let $f$ be the centered first-place count vector. Write $y_i$ for the number of $iXY$ ballots and $z_{ij}$ for the number of $ijX$ ballots. Set
\[
  T=12\sum_i y_i+18\sum_{i\ne j}z_{ij},\qquad
  d=\left[3y-\sum_{i\ne j}z_{ij}(3e_i+15e_j)\right].
\]
On the first three coordinates, $84E^\top\bar q$ and $84E\bar q$ are respectively $-36f+d-(T/6)\one$ and $54f-d+(T/6)\one$. The last coordinates are $T$ and $-T$. These identities follow by adding the twelve possible contributions. The inverse $B_0^{-1}$ has upper block $-(12/5)(I-\one\one^\top/3)$, ones elsewhere off the diagonal and last diagonal entry $-5/2$. Hence
\[
 84^2 H=\frac{12}{5}\left(1944\|f-5d/216\|_2^2
                          -\|d\|_2^2/24\right)+\frac72 T^2 .
\]
The triangle inequality gives $\|d\|_2\le 2T/3$ by checking one ballot of each kind. For $r=1,2$ the evenly rounded ordinary profile has $H=108/245$. Any competitor at or below this coefficient has $T\le30$, by retaining the last term and the negative square. Thus $\|d\|_2\le20$ and the positive square gives $\|f\|_2<4/3$.

Subtract $t$ from each first-place count. Test all triples from $\{-1,0,1,2\}$ summing to $r$. For each triple choose a multiset of at most two of the nine additional types and assign the remaining first places to ordinary types. The displayed quadratic gives the complete list of minimizers up to permutation.
\begin{center}
\begin{tabular}{cccc}
\toprule
$r$ & First places after subtraction & Additional types & Minimum $H$\\
\midrule
1 & $(0,0,1)$ & none & $108/245$\\
2 & $(0,1,1)$ & $BAX$ & $723/1960$\\
\bottomrule
\end{tabular}
\end{center}
The bounded count deviations give only finitely many possible $E$, so a strict separation in $H$ suffices for all sufficiently large $n$. Substituting these two choices into $V(B)$ gives the formulas of Theorem~\ref{thm:threefinite}. This proof does not specify the onset of the formulas.

\end{document}